\documentclass[preprint,NumberedRefs]{JASA}

\let\linenumbers\relax

\usepackage{mathtools}
\usepackage{bm}
\usepackage{booktabs}
\usepackage{graphicx}

\newcommand{\abs}[1]{\left|#1\right|}
\newcommand{\gain}{\mathcal{G}}
\newcommand{\dd}{\mathrm{d}}
\newcommand{\jone}{j_{1,1}}
\newcommand{\Rs}{R_{\mathrm{s}}}

\newcommand{\figw}{\ifdim\linewidth>4in 4in\else\linewidth\fi}
\begin{document}

\title[Sound radiation from an unflanged pipe]{Sound radiation from an unflanged circular pipe:
full-range approximations, benchmarks and comparison with other radiators}

\author{Ronald M. Aarts}
\email{r.m.aarts@tue.nl}
\affiliation{Department of Electrical Engineering,
             Eindhoven University of Technology,
             P.O.\ Box 513, 5600 MB Eindhoven, The Netherlands}

\date{\today}

% ---------------------------------------------------------------
\begin{abstract}
Compact approximations, built from rational, exponential and square-root functions, are given for the sound radiation from a rigid,
unflanged circular pipe, valid over the whole range of plane-wave propagation, $0<ka<3.832$,
with $k$ the wavenumber and $a$ the pipe radius.
Their relative errors are below 0.05\% for the reflection coefficient and
for the on-axis and backward power gain, and the end correction is accurate to $0.002a$;
earlier approximations are at least 13 times less accurate.
The approximations follow from the exact solution of Levine and Schwinger (1948), which requires laborious integrals.
High-precision evaluation of that solution confirms to 50 digits the static end correction $0.612701a$, and not
the $0.6133a$ published with it; the correct value had been reported earlier, but the older one has been copied in later work.
The directivity has no nulls but a weak back lobe, and the group delay of the reflected wave is negative for $ka>2.87$.
Exact benchmark values and code are provided, and the radiation impedance and on-axis
gain are compared with those of a baffled piston and a spherical cap.
\end{abstract}


\maketitle

% ================================================================
\section{Introduction}
\label{sec:intro}
% ================================================================

The open end of a pipe determines the reflection and radiation of sound in musical
instruments, ventilation and exhaust ducts, loudspeaker ports and impedance tubes.
The exact solution for the unflanged circular pipe, obtained by Levine and Schwinger in 1948,
is still the standard benchmark for approximate formulae, numerical solvers and impedance
models, but it is laborious to evaluate, and one of its numbers, the static end correction,
has been quoted with a small error ever since.
This paper confirms the correct value and makes the whole solution
easy to use.
At low frequency, $ka\ll1$ ($k=\omega/c$ is the wavenumber and $a$ the pipe
radius), the plane wave in the pipe is almost completely reflected at the
open end, and the pipe behaves as if it were lengthened by an \emph{end
correction} $\ell$ and terminated by a pressure-release plane.

Rayleigh\cite{Rayleigh1896} assumed the pipe to end in an infinite rigid flange
and a uniform velocity over the mouth, which gives $\ell/a=8/(3\pi)=0.849$.
For the pipe without a flange he estimated, from his own experiments and
those of Bosanquet, a value of about $0.6a$, and direct measurements gave
values between $0.58a$ and $0.66a$ (see Ref.~\onlinecite{Levine1948}).
The exact solution for the unflanged pipe was obtained by Levine and
Schwinger\cite{Levine1948} with the Wiener--Hopf technique.
This paper by Levine and Schwinger is abbreviated here as LS (Ref.~\onlinecite{Levine1948});
equations of LS are quoted as LS Eq.~(VI.3), etc.
The solution holds for axisymmetric excitation and for $0<ka<\jone$, where
$\jone$ is the first zero of the Bessel function $J_1$ (see Ref.~\onlinecite{dlmf}, Sec.~10.21; $\jone=3.831\,705\,970$).
In this range the plane wave is the only axisymmetric mode that propagates in the pipe;
$ka=\jone$ is the cut-on of the first higher axisymmetric mode, and non-axisymmetric
modes are not excited by an axisymmetric field.
LS found a static end correction $\ell_0/a=0.6133$ for $ka\to0$, and gave the
reflection coefficient, the end correction and the power-gain function as
integrals [LS Eqs.~(VI.3), (VI.4) and (VI.9)].
These formulas are exact but not easy to evaluate: the integrands contain
Bessel functions, one has a logarithmic singularity at $x=\jone$, and the
gain needs a further integral for every angle.
LS remark that approximations are not easily devised, and give
closed forms only for $ka<1$ and $ka>1$ [LS Eqs.~(VII.1) and (VII.2)], which
deviate by up to 3\% from the exact value near $ka=1$ and say little about
the end correction for $ka>1$.
Over the whole range the LS results are available as graphs, or as fitted
formulae, either of limited range ($ka\le2$, using $\ell_0/a=0.6133$)\cite{Davies1980}
or with errors of one to several percent.\cite{Silva2009,tupov2016,tupov2019}

This paper (i) gives accurate full-range approximations of the
reflection-coefficient modulus, the on-axis and backward gain and the end
correction, obtained by direct fitting to exact values, and compares them with published approximations (Sec.~\ref{sec:approx});
(ii) derives the group delay of the reflected wave (Sec.~\ref{ssec:group}) and notes that the radiation impedance can be approximated by a passive RLC network (Sec.~\ref{ssec:Z});
(iii) provides exact benchmark values;
(iv) confirms, to many digits, that the static end correction is
$0.612701\ldots$ and not $0.6133$, as already noted, for example, by Tupov\cite{tupov2016,tupov2019}
and given in a textbook,\cite{rienstra2026} and documents how the 0.1\% error has been copied
into later literature (Sec.~\ref{sec:l0}); and (v) compares the pipe with the baffled
piston and the spherical cap (Sec.~\ref{sec:piston}).

% ================================================================
\section{Exact results}
\label{sec:exact}
% ================================================================

A rigid, thin-walled semi-infinite pipe of radius $a$ is open at its
end, which is taken as the reference plane.
The time dependence is $\exp(-i\omega t)$.
For $0<ka<\jone$ the velocity-potential reflection coefficient of the plane
mode is\cite{Levine1948}
\begin{equation}
  R = -\abs{R}\,e^{2ik\ell},
  \label{eq:R}
\end{equation}
with, following LS (Eqs.~VI.3 and VI.4), the modulus
\begin{equation}
  \abs{R} = \exp\!\left\{-\frac{2ka}{\pi}\int_0^{ka}
     \frac{\Theta(x)\,\dd x}{x\,[(ka)^2-x^2]^{1/2}}\right\},
  \label{eq:Rmag}
\end{equation}
and the end correction
\begin{align}
  \frac{\ell}{a} &= \frac1\pi\int_0^{ka}
     \frac{\ln\!\bigl[\pi J_1(x)M(x)\bigr]}
          {x\,[(ka)^2-x^2]^{1/2}}\,\dd x \notag\\
   &\quad+\frac1\pi\int_0^{\infty}
     \frac{\ln\!\bigl[1/\bigl(2I_1(x)K_1(x)\bigr)\bigr]}
          {x\,[x^2+(ka)^2]^{1/2}}\,\dd x .
  \label{eq:ell}
\end{align}
Here $M(x)=[J_1^2(x)+Y_1^2(x)]^{1/2}$ and $\Theta(x)=\tan^{-1}[-J_1(x)/Y_1(x)]$ on the continuous branch
with $\Theta(0)=0$ and $\Theta(\jone)=\pi$, i.e.\
$\Theta=\operatorname{atan2}[J_1(x),-Y_1(x)]$; the principal value of the arctangent would jump by $\pi$ at the zero of $Y_1$ at $x=2.197$.
$J_1,Y_1$ are the Bessel
functions of order one (LS write $N_1$ for $Y_1$), and $I_1,K_1$ the
modified ones.
The power-gain function $\gain(\vartheta)$, normalised to a monopole
($\gain=1$), is, in the form of LS Eq.~(VI.9),
\begin{align}
  \gain(\vartheta) &=
   2\sqrt{\tfrac{2ka}{\pi}}\;
   \frac{J_1(ka\sin\vartheta)}{\sin\vartheta\,\sqrt{1+\cos\vartheta}}
   \nonumber\\
  &\quad\times\frac{\abs{R}}{1-\abs{R}^2}\;
   e^{\,ka\cos\vartheta-T(\vartheta)},
  \label{eq:G}\\
  T(\vartheta) &= \frac1\pi\int_0^\infty
   \frac{\tan^{-1}\!\bigl[K_1(x)/\pi I_1(x)\bigr]\,x\,\dd x}
        {q\,(q+ka\cos\vartheta)},
  \label{eq:T}
\end{align}
where $q=[x^2+(ka)^2]^{1/2}$.
The gain on and opposite to the axis is
\begin{equation}
  \gain(0)=\frac{(ka)^2}{1-\abs{R}^2},\qquad
  \gain(\pi)=\abs{R}^2\gain(0).
  \label{eq:Gspecial}
\end{equation}
For a plane wave incident from outside at the angle $\vartheta$ to the axis, the
absorption cross section of the pipe is\cite{Levine1948}
$\sigma(\vartheta)=\pi a^2\,\gain(\vartheta)/\gain(0)$ (reciprocity), so that for normal incidence
it equals the mouth area $\pi a^2$, independent of frequency.

All expressions were evaluated numerically with adaptive quadrature, both in double
precision (Python, Python Software Foundation, Wilmington, DE) and with high-precision arithmetic, i.e.\ with a chosen number of digits,
here 30 to 150 (Mathematica, Wolfram Research, Champaign, IL).
The alternative forms (VI.5) and (VI.6) of LS reproduce
Eqs.~(\ref{eq:Rmag}) and (\ref{eq:ell}) to $10^{-15}$ and $10^{-8}$, and
Eq.~(\ref{eq:G}) is normalised, $\int_0^\pi\gain\sin\vartheta\,\dd\vartheta=2$
[LS Eq.~(VI.10)], to $10^{-11}$.
LS Eq.~(VI.8), the other form of the gain function, agrees with
Eq.~(\ref{eq:G}) to $10^{-10}$ if the square root in the denominator of the integral in its
exponent is $[(ka)^2-x^2]^{1/2}$; in the copy of LS used here it is printed
as $[x^2+(ka)^2]^{1/2}$, which appears to be a misprint.

% ================================================================
\section{The static end correction}
\label{sec:l0}
% ================================================================

For $ka\to0$ the first integral in Eq.~(\ref{eq:ell}) vanishes, and
\begin{equation}
  \frac{\ell_0}{a}=\frac1\pi\int_0^\infty\frac{1}{x^2}\,
        \ln\frac{1}{2I_1(x)K_1(x)}\,\dd x .
  \label{eq:l0}
\end{equation}
LS quote the value $0.6133$ for this integral.
Evaluation with adaptive quadrature in Mathematica with a working precision of 120 digits, confirmed by a second run with 150 digits and by an independent evaluation in Python (ancillary files), gives
\begin{equation}
  \frac{\ell_0}{a}=0.612\,701\,035\,929\,805\,249\,839\,050\,5\ldots
  \label{eq:l00}
\end{equation}
(more digits are given in the ancillary files).
The LS value is thus too large by $0.0006a$ (0.10\%); the first two
decimals are correct.
The figure $0.6133$ is found in later work: in the measurements of Peters \emph{et al.},\cite{Peters1993} where it is attributed to LS, as the constraint $\eta=0.6133$ in the formulae of Silva \emph{et al.},\cite{Silva2009} in recent organ-pipe work,\cite{Schefter2024} and as Eq.~(3) of a comparison of end corrections of radiators.\cite{Bellows2024}
The value of Eq.~(\ref{eq:l00}) has been reported before: by Tupov,\cite{tupov2016} who obtained $0.612701078$ and tabulated $\ell/a$ for $0\le ka\le3.8317$ (to eight digits, in agreement with the present values for $ka\le3$), and who later\cite{tupov2019} gave simple fits of $\abs{R}$ and $\ell/a$ (his Eqs.~20 and 21, with errors up to 0.8\% and 2\% for $ka\le3.5$, i.e.\ much larger than those of Sec.~\ref{sec:approx}; see Table~\ref{tab:comp}), and in the textbook of Rienstra and Hirschberg\cite{rienstra2026} (to nine digits; Sec.~7.9 and Sec.~6.7).
The textbook of Beranek and Mellow gives only the approximation $2a/\pi=0.637a$ for the unflanged tube (Eq.~4.8 of Ref.~\onlinecite{Beranek2019}), which is 4\% higher than Eq.~(\ref{eq:l00}).
The correction is small, but at the 0.1\% level it matters for
benchmark values used to validate numerical solvers and impedance models,
and for fits that impose the static value as a constraint.
With the exact flanged value $\ell_{\rm fl}/a=0.8216$ (Norris and
Sheng\cite{Norris1989}) one finds that the flange increases the end correction by
$\ell_{\rm fl}-\ell_0=0.209a$.
This is close to the flange correction determined experimentally by Rayleigh
(about $0.2a$) and, in a repetition, by Bosanquet ($0.25a$),\cite{Rayleigh1899,Rayleigh1896}
from which Rayleigh derived about $0.6a$ for the unflanged pipe.

% ================================================================
\section{Full-range approximations}
\label{sec:approx}
% ================================================================

Errors are quoted as relative errors, in percent, for $\abs{R}$, $\gain(0)$ and $\gain(\pi)$,
and as absolute errors, in units of the pipe radius $a$, for the end correction $\ell$.

\subsection{Reflection coefficient and gain}
\label{ssec:R}

\begin{figure}[h]
\centering
\includegraphics[width=\figw]{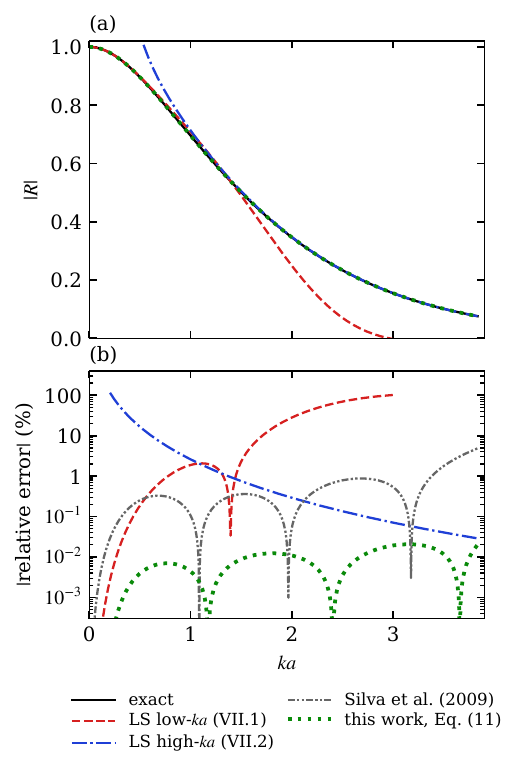}
\caption{(a) Modulus of the reflection coefficient, exact
[Eq.~(\ref{eq:Rmag})], the LS low- and high-frequency forms
[Eqs.~(\ref{eq:Rlow}) and (\ref{eq:Rhigh})] and the full-range approximation
Eq.~(\ref{eq:Rfit}). (b) Absolute values of the relative errors, on a logarithmic scale, of the LS forms, of the formula of Silva \emph{et al.}\cite{Silva2009}
and of Eq.~(\ref{eq:Rfit}); the dips are sign changes.}
\label{fig:R}
\end{figure}

The low- and high-$ka$ forms of LS [LS Eqs.~(VII.1) and (VII.2)],
\begin{align}
  \abs{R}&\approx e^{-(ka)^2/2}\bigl\{1+\tfrac16(ka)^4\bigl[\ln\tfrac{1}{\gamma ka}+\tfrac{19}{12}\bigr]\bigr\},
  \label{eq:Rlow}\\
  \abs{R}&\approx(\pi ka)^{1/2}e^{-ka}\bigl[1+\tfrac{3}{32(ka)^2}\bigr],
  \label{eq:Rhigh}
\end{align}
with $\gamma=e^{\gamma_{\rm E}}=1.781$ (the exponential of Euler's constant), have errors of $+1.9\%$ and $+2.6\%$ at
$ka=1$ and are poor outside their range (Fig.~\ref{fig:R}).
Substituting a simple function for the integrand function
$\Theta(x)/x$ in Eq.~(\ref{eq:Rmag}), as was done for the Struve
functions,\cite{aarjan03,aarjan16} did not lead to a convenient closed form, so the
approximations are fitted directly to exact values of $-\ln\abs{R}$.
A rational function of $ka$ in the exponent, which reproduces the exact small-$ka$ limit $-\ln\abs{R}\to(ka)^2/2$ (LS Eq.~VII.1), is sufficient:
\begin{equation}
  -\ln\abs{R}\approx(ka)^2\,\frac{1+2\,ka+d_0\,(ka)^2}{2+d_1\,ka+d_2\,(ka)^2},
  \qquad 0<ka<\jone ,
  \label{eq:Rfit}
\end{equation}
with the coefficients $d_0$, $d_1$ and $d_2$ of Table~\ref{tab:coef}.
The coefficient of $ka$ in the numerator was fixed at 2.
The other three were obtained by a nonlinear least-squares fit (Levenberg--Marquardt) that minimises
the relative errors of $\abs{R}$ and of $\gain(0)$ simultaneously, on exact values from
Eq.~(\ref{eq:Rmag}) at about 1100 values of $ka$ between $10^{-3}$ and $\jone$, and rounding
the result to four digits, taking among the neighbouring rounded values the set with the smallest maximum error (Python code in the ancillary files); the errors of the rounded coefficients of Table~\ref{tab:coef} were reproduced with independent Mathematica code.
The maximum relative errors are 0.021\% for $\abs{R}$ and 0.033\% and 0.043\% for $\gain(0)$ and $\gain(\pi)$, which follow from Eq.~(\ref{eq:Gspecial}); the error of $\abs{R}$ is shown in Fig.~\ref{fig:R}(b) and compared with that of published approximations in Table~\ref{tab:comp}.

\begin{table}[h]
\caption{Coefficients of Eqs.~(\ref{eq:Rfit}) and (\ref{eq:ellfit}).}
\label{tab:coef}
\begin{ruledtabular}
\small
\begin{tabular}{lcccc}
Eq.~(\ref{eq:Rfit}) & $d_0$ & $d_1$ & $d_2$ & \\
 & 0.01395 & 4.045 & 2.243 & \\
\colrule
Eq.~(\ref{eq:ellfit}) & $q_1$ & $q_2$ & $q_3$ & $q_4$ \\
 & $-0.31706$ & 1.0914 & 0.28302 & 0.33439 \\
\end{tabular}
\end{ruledtabular}
\end{table}

\subsection{End correction}
\label{ssec:ell}

\begin{figure}[h]
\centering
\includegraphics[width=\figw]{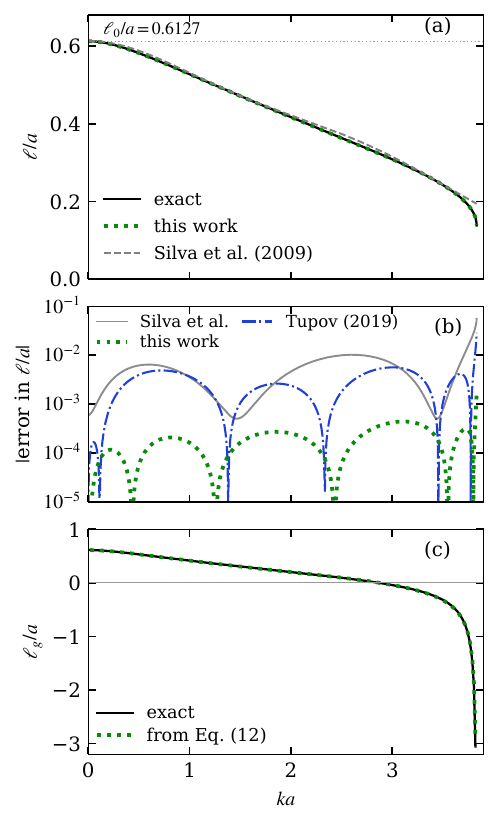}
\caption{(a) End correction $\ell/a$, exact [Eq.~(\ref{eq:ell})] with the corrected static value
$\ell_0/a=0.6127$, the approximation Eq.~(\ref{eq:ellfit}) and the formula of Silva \emph{et al.}\cite{Silva2009};
(b) Absolute errors, in units of $a$, on a logarithmic scale, of Eq.~(\ref{eq:ellfit}), of the formula of Silva \emph{et al.}, and of Eq.~21 of Tupov\cite{tupov2019}; the dips are sign changes. (c) Group end correction $\ell_g/a$ [Eq.~(\ref{eq:lg})], exact and from Eq.~(\ref{eq:ellfit}).}
\label{fig:ell}
\end{figure}

The end correction varies little for $ka<1$ and then falls steeply, with a square-root
singularity at the cut-off, caused by the logarithmic singularity at $x=\jone$ of the integrand of the first integral in Eq.~(\ref{eq:ell}).
A rational function with the exact $\ell_0$ at $ka=0$, plus a term that reproduces
the square-root behaviour, is accurate over the whole range:
\begin{multline}
  \frac{\ell}{a}\approx\frac{\ell_0}{a}\left[1+\frac{q_1(ka)^2}{1+q_2ka+q_3(ka)^2}\right]\\
   {}+q_4\left[\sqrt{1-ka/\jone}-1+\frac{ka}{2\jone}\right],
  \label{eq:ellfit}
\end{multline}
with the coefficients $q_1,\ldots,q_4$ of Table~\ref{tab:coef} and $\ell_0/a=0.612701$ fixed,
obtained by least squares on the absolute error of $\ell/a$ on the same $ka$ values.
The correction in the first term and the square-root term both vanish quadratically at $ka=0$, so that $\ell_0$ is exact and the slope there is zero, as for the exact $\ell/a$.
The errors of Eq.~(\ref{eq:ellfit}) are shown in Fig.~\ref{fig:ell}(b) and compared with those of published approximations in Table~\ref{tab:comp}.

Table~\ref{tab:comp} compares the present approximations with the published ones that cover the whole range or most of it.

\begin{table}[h]
\caption{Maximum errors of published approximations for $0<ka\le3$ and for $0<ka<\jone$ (the latter beyond the stated range $ka\le3$ of Ref.~\onlinecite{Silva2009}): relative error of $\abs{R}$ and absolute error of $\ell/a$, compared with Eqs.~(\ref{eq:Rfit}) and (\ref{eq:ellfit}) (``This work'').}
\label{tab:comp}
\begin{ruledtabular}
\footnotesize
\begin{tabular}{lcccc}
 & \multicolumn{2}{c}{$\abs{R}$ (\%)} & \multicolumn{2}{c}{$\ell/a$ ($\times10^{-3}$)} \\
 & $ka\le3$ & $<\jone$ & $ka\le3$ & $<\jone$ \\
\hline
Silva \emph{et al.}\cite{Silva2009} (Eqs.~21, 22) & 0.88 & 4.9 & 10 & 56 \\
Norris and Sheng\cite{Norris1989} (Eqs.~27, 30) & 2.5 & 11 & 12 & 128 \\
Tupov\cite{tupov2019} (Eqs.~20, 21) & 0.79 & 0.79 & 5.7 & 29 \\
This work & 0.019 & 0.021 & 0.42 & 1.9 \\
\end{tabular}
\end{ruledtabular}
\end{table}

% ================================================================
\section{Consequences of the approximations}
\label{sec:conseq}
% ================================================================

\subsection{Radiation impedance}
\label{ssec:Z}

With Eqs.~(\ref{eq:R}), (\ref{eq:Rfit}) and (\ref{eq:ellfit}) the
complex reflection coefficient and the radiation impedance of the pipe mouth,
\begin{equation}
  \frac{Z}{\rho c}=\frac{1+R}{1-R},
  \label{eq:ZR}
\end{equation}
which refers to the mouth plane, are available in closed form for $0<ka<\jone$ (Sec.~\ref{sec:piston} compares it with those of other radiators).
With Eqs.~(\ref{eq:Rfit}) and (\ref{eq:ellfit}) the impedance $Z/\rho c$ has a relative error below 0.08\% for $ka\le3.5$ and 0.23\% at the cut-off.
A short Python function that evaluates these, including $\gain(0)$, $\gain(\pi)$ and $Z/\rho c$, is given in the ancillary files.

The impedance cannot be represented exactly by a finite passive network, because $Z/\rho c$ is not a rational function of $s=-i ka$ (it contains a logarithmic term at low $ka$ and a square-root cusp at the cut-off).
A network approximation is nevertheless attractive, because it allows the pipe mouth to be used directly in circuit and time-domain simulations.
For $ka\le3.5$ the impedance can be approximated to within 0.05\% by a passive RLC network (the mass $\ell_0$, a conductance and four parallel RLC branches, listed in the ancillary files); the error rises to about 5\% at the cut-off.
The derivation of such networks, in the spirit of the ladder networks for the baffled piston\cite{aarts2026pist} and the spherical cap,\cite{aarts2026cap} will be reported in future work.

\subsection{Group end correction}
\label{ssec:group}

The reflected wave $R=-\abs{R}e^{2ik\ell}$ has the phase $2ka\,\ell/a$, so that its group delay relative to the mouth plane is $\tau_g=2(a/c)\,\ell_g/a$
with the group end correction
\begin{equation}
  \frac{\ell_g}{a}=\frac{d\,(ka\,\ell/a)}{d\,(ka)}=\frac{\ell}{a}+ka\,\frac{d(\ell/a)}{d(ka)} .
  \label{eq:lg}
\end{equation}
Figure~\ref{fig:ell}(c) shows $\ell_g/a$, exact and from differentiating Eq.~(\ref{eq:ellfit}); it equals $\ell_0/a$ at $ka=0$, changes sign at $ka\approx2.87$ and tends to $-\infty$ at the cut-off.

\subsection{Directivity}
\label{ssec:dir}

\begin{figure}[h]
\centering
\includegraphics[width=\figw]{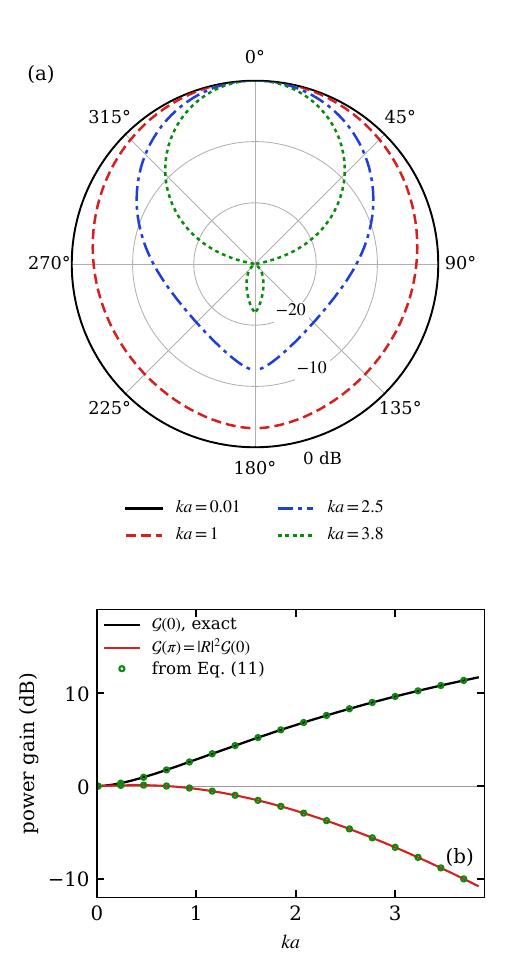}
\caption{(a) Power gain $\gain(\vartheta)$ relative to $\gain(0)$, in dB, for
$ka=0.01$, 1, 2.5 and 3.8 [Eq.~(\ref{eq:G})]; for $ka=0.01$ the pattern is circular and coincides with the 0~dB circle. (b) On-axis gain $\gain(0)$ and backward gain
$\gain(\pi)$ in dB, exact [Eq.~(\ref{eq:Gspecial})] and with $\abs{R}$ from Eq.~(\ref{eq:Rfit}) (circles).}
\label{fig:G}
\end{figure}

For $ka<\jone$ the gain has no nulls, because $J_1(ka\sin\vartheta)>0$, but a weak back lobe, $\gain(\pi)=\abs{R}^2\gain(0)$ (Fig.~\ref{fig:G}(a)).
The closed-form pattern of LS Eq.~(VII.5), based on an assumed field
at the mouth, is within about 1~dB of the exact gain for $\vartheta<90^\circ$
and $ka\le3$, but as printed it vanishes for $\vartheta=\pi$; its error exceeds 4~dB beyond $\vartheta\approx130^\circ$.
This appears to be a misprint: the last term of the bracket in LS Eq.~(VII.5), $(1-\cos^2\vartheta)\abs{R}^2$,
should read $(1-\cos\vartheta)^2\abs{R}^2$ as follows from LS Eq.~(VII.4), and only then does the normalisation of LS Eq.~(VI.10) hold ($\int_0^\pi\gain\sin\vartheta\,d\vartheta=2$; the printed form gives 1.7 to 2.0); the corrected pattern gives
$\gain(\pi)=\abs{R}^2\gain(0)$ and is within 0.7~dB ($ka\le1$) and 1.6~dB ($ka\le3$) of the exact gain at all angles.
At the cut-off $\gain(0)=14.77$ and $\gain(\pi)=0.0845$.
Exact benchmark values are given in the ancillary files.

% ================================================================
\section{Comparison with the baffled piston and the spherical cap}
\label{sec:piston}
% ================================================================

The pipe is compared with two reference radiators that are also models of loudspeakers.
The first is the rigid circular piston of the same radius in an infinite baffle, which radiates into a half space (Sec.~4.19 of Ref.~\onlinecite{Beranek2019}; \S302 of Ref.~\onlinecite{Rayleigh1896}).
The second is the rigid spherical cap of half-angle $\theta_0$ on a rigid sphere of radius $\Rs$, which radiates into the full space and models a loudspeaker in a closed box;\cite{aartjan09}
its aperture radius is $a=\Rs\sin\theta_0$, and the results below are for $\theta_0=\pi/8$ and uniform normal velocity on the cap.

The comparison is made through the normalised radiation impedance $Z/\rho c=r+ix$, with the radiation resistance $r$ and the reactance $x$,
which is the ratio of the mean pressure on the radiating surface to $\rho c$ times its velocity.
With the time dependence $\exp(-i\omega t)$ used throughout, the reactance of a mass is negative.
For the pipe $Z/\rho c$ is Eq.~(\ref{eq:ZR}).
For the piston
\begin{equation}
  \frac{Z_p}{\rho c}=1-\frac{J_1(2ka)}{ka}-i\,\frac{\mathbf{H}_1(2ka)}{ka},
  \label{eq:Zp}
\end{equation}
with $\mathbf{H}_1$ the Struve function, for which approximations are available\cite{aarjan03,aarjan16}
(Eqs.~13.116--13.118 of Ref.~\onlinecite{Beranek2019} use $\exp(+i\omega t)$ and thus the opposite sign of the reactance),
and for the cap, with the mean pressure taken over the cap,\cite{aartjan09,aarjan11}
\begin{equation}
  \frac{Z_c}{\rho c}=\frac{i}{1-\cos\theta_0}\sum_{n=0}^{\infty}\frac{2W_n^2}{2n+1}\,\frac{h_n(k\Rs)}{h_n'(k\Rs)},
  \label{eq:Zc}
\end{equation}
with $k\Rs=ka/\sin\theta_0$, $h_n$ the spherical Hankel function of the first kind, $W_0=\tfrac12(1-\cos\theta_0)$ and $W_n=\tfrac12[P_{n-1}(\cos\theta_0)-P_{n+1}(\cos\theta_0)]$ for $n\ge1$ ($P_n$ are Legendre polynomials).
The sum converges slowly; code for Eq.~(\ref{eq:Zc}) and for the directivity factor of the cap is given in the ancillary files.
The on-axis gain of the piston, $\gain_p(0)=(ka)^2/[1-J_1(2ka)/ka]$, is its directivity factor.

For $ka\ll1$ all three impedances reduce to a resistance proportional to $(ka)^2$ and the reactance $-ka\,\ell/a$ of a lumped acoustic mass,
$Z_A=-i\omega M_A$ with $M_A=\rho\ell/S$ (Sec.~4.2 of Ref.~\onlinecite{Beranek2019}; Eq.~(1) of Ref.~\onlinecite{Bellows2024}), which defines the end correction $\ell$;
here $S=\pi a^2$ for the pipe and the piston and the curved area of the cap for the cap.
Eq.~(\ref{eq:ZR}) with $\abs{R}\approx1-\tfrac12(ka)^2$ (LS Eq.~VII.1) and $e^{2ik\ell}\approx1+2ik\ell$ gives the first line below, the expansion of Eq.~(\ref{eq:Zp}) the second (with $\ell_p/a=8/(3\pi)$, Eq.~4.5 of Ref.~\onlinecite{Beranek2019}), and the resistance of a monopole with the volume velocity of the cap, $(k\Rs)^2\,S/(4\pi\Rs^2)$, the third:
\begin{align}
  \frac{Z}{\rho c}&\approx\tfrac14(ka)^2-i\,ka\,\frac{\ell_0}{a}, &
  \frac{\ell_0}{a}&=0.6127,
  \label{eq:Zpipe}\\
  \frac{Z_p}{\rho c}&\approx\tfrac12(ka)^2-i\,ka\,\frac{\ell_p}{a}, &
  \frac{\ell_p}{a}&=\frac{8}{3\pi}=0.849,
  \label{eq:Zpist}\\
  \frac{Z_c}{\rho c}&\approx\frac{(ka)^2}{2(1+\cos\theta_0)}-i\,ka\,\frac{\ell_c}{a}, &
  \frac{\ell_c}{a}&=0.665.
  \label{eq:Zcap}
\end{align}
The pipe value $\ell_0$ is the one corrected in Sec.~\ref{sec:l0}, and $\ell_c$ (for $\theta_0=\pi/8$, radial motion) agrees with Ref.~\onlinecite{aarts2026cap}, which gives $0.665$ for radial and $0.644$ for axial motion, both times the projected radius $\Rs\sin\theta_0$.
The resistance of the pipe is half that of the piston, because the pipe radiates into the full space and the piston into a half space only; the cap radiates into the full space as well and has the same low-frequency resistance as the pipe within 4\%.
The reactance of the pipe is smaller than that of the piston by the factor $0.6127/0.8488=0.72$, that of the cap lies in between; for the cap, Bellows\cite{Bellows2024} found a smallest end correction of $0.6167$ times the cap radius, just above the pipe value.

\begin{figure}[h]
\centering
\includegraphics[width=\figw]{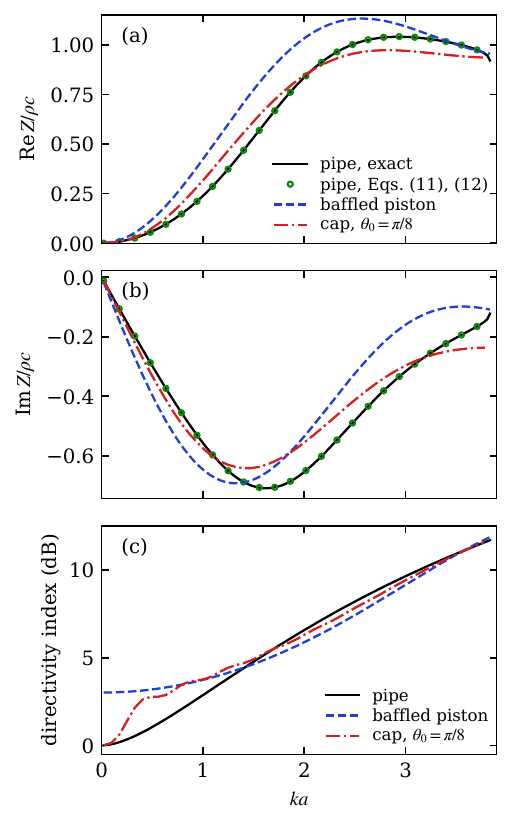}
\caption{Pipe [exact, and from Eqs.~(\ref{eq:Rfit}) and (\ref{eq:ellfit}), circles], baffled piston of the same radius and rigid spherical cap with half-angle $\theta_0=\pi/8$ and aperture radius $a=\Rs\sin\theta_0$ (uniform normal velocity):
(a) real part and (b) imaginary part of the normalised radiation impedance $Z/\rho c$; (c) directivity index $10\log_{10}\gain(0)$.}
\label{fig:dir}
\end{figure}

Beyond this low-frequency range the impedances follow Eqs.~(\ref{eq:ZR}), (\ref{eq:Zp}) and (\ref{eq:Zc}) and are shown for $0<ka<\jone$ in Fig.~\ref{fig:dir}(a,b). The resistances approach 1 for all three, but the pipe and the cap follow each other closely
(largest difference of $Z/\rho c$ 0.11, against 0.24 between pipe and piston), for example at $ka=1$ with $Z/\rho c=0.238-0.558\,i$ (pipe), $0.316-0.575\,i$ (cap) and $0.423-0.647\,i$ (piston).
For this cap the pipe is thus a better model than the baffled piston, which is plausible because both radiate into the full space.
The on-axis gain of the pipe, Eq.~(\ref{eq:Gspecial}), tends to 1 for $ka\to0$ (monopole), as does the directivity factor of the cap, whereas that of the piston tends to 2 (hemispherical radiation).
For larger $ka$ all three approach $(ka)^2$: at $ka=3$ the gains are 9.22 (pipe), 8.74 (cap) and 8.24 (piston), and at the cut-off 14.77, 14.84 and 15.38, corresponding to a directivity index of about 11.7~dB (Fig.~\ref{fig:dir}(c)).
The rise of the directivity index of the cap from 0 to about 3~dB for $0.1<ka<0.5$ is the baffle step familiar from loudspeaker design.\cite{aarjan11}
Unlike the piston, the pipe has a weak back lobe, and its polar patterns (Fig.~\ref{fig:G}(a)) resemble the measured patterns of a loudspeaker in a box and those of the cap (Fig.~2 of Ref.~\onlinecite{aartjan09}), because these radiate into the full space.
Ref.~\onlinecite{aarjan11} compares a loudspeaker with the cap for quantities relevant to audio engineers (baffle-step response, sound power and directivity, acoustic center), including a real loudspeaker in a small box.

% ================================================================
\section{Conclusions}
\label{sec:conclusions}
% ================================================================

Simple approximations reproduce the exact Levine--Schwinger
reflection coefficient and on-axis and backward gain with relative errors below 0.05\%, and
the end correction to within $0.002a$ (absolute), over the whole range of plane-wave propagation,
$0<ka<3.832$; earlier approximations are at least 13 times less accurate (Table~\ref{tab:comp}).
With them the reflection coefficient, the radiation impedance and the end correction are
available in closed form; exact benchmark values for validating
numerical solvers and impedance models are given in the ancillary files.
For $ka\le3.5$ the impedance can also be represented by a passive RLC network, which makes the pipe mouth usable in circuit and time-domain simulations.
The static end correction of the unflanged pipe is $\ell_0/a=0.612701$; the
value $0.6133$ of LS, which has been repeated in the literature, is 0.1\% too high.
This was already pointed out by Tupov\cite{tupov2016,tupov2019} and the exact value is
also given by Rienstra and Hirschberg;\cite{rienstra2026} the present work adds a
50-digit confirmation and an overview of where the older value is still in use.
Compared with the baffled piston, the pipe has half the low-frequency resistance,
a smaller end correction and a lower on-axis gain at low frequency, but a similar
on-axis gain near the cut-off; the spherical cap resembles the pipe more than the piston does.
The directivity has no nulls but a weak back lobe, and the group end correction changes sign at $ka\approx2.87$ and diverges at the cut-off.
Two apparent misprints in LS (Eqs.~VI.8 and VII.5) were identified. The benchmark values allow numerical solvers to be checked near $ka\approx1$ and near the cut-off.

\section*{Ancillary Files}
Ancillary files (directory anc of this arXiv submission) contain Mathematica and Python
code that reproduces all numbers and figures, a short Python function for the approximations, the series for the spherical cap,
the element values and fitting code of the passive network, a table of exact benchmark values (Mathematica and Python agree to the digits given), and the value of $\ell_0/a$ to 80 digits.

% \begin{acknowledgments}
% \end{acknowledgments}

\section*{Author Declarations}
\noindent\textit{Conflict of Interest.} The author has no conflicts to disclose.

\noindent\textit{Use of AI.} An AI assistant (Claude, Anthropic) was used to help improve the English of the manuscript and to verify the Python code and numerical results. The author checked all content and takes responsibility for it.

\section*{Data Availability}
The data that support the findings of this study are available within the article and its
ancillary files.

\bibliography{pipe_radiation}

\end{document}